\documentclass[a4paper,11pt]{article}

\usepackage{jcappub}
\usepackage{pkgs}

\title{\boldmath New insights into relaxation and soliton formation in self-interacting wave dark matter}

\author[a,1]{Jiajun Chen\note{These authors contributed equally to this work.}}
\author[b,1,2]{and Hong-Yi Zhang\note{Corresponding author.}}
\affiliation[a]{School of Physical Science and Technology, Southwest University, Chongqing 400715, China}
\affiliation[b]{Tsung-Dao Lee Institute \& School of Physics and Astronomy, Shanghai Jiao Tong University, Shanghai 201210, China}

\emailAdd{chenjiajun@swu.edu.cn}
\emailAdd{hongyi18@sjtu.edu.cn}

\abstract{
Ultralight dark matter could form dense, self-gravitating cores called solitons. These cores could serve as probes of dark matter, and predicting their abundance requires an estimate of their formation time. We calculate the time for scattering to redistribute momentum in a halo with local and density-gradient self-interactions and test its coupling dependence in simulations. We argue that, with Newtonian gravity alone, solitons can form on this relaxation time scale if a coherent seed binds promptly. Strong repulsive interactions can make fluctuations harder to bind and delay core formation. We give a simple criterion for when repulsion significantly raises the mass required for binding. In this regime, using the relaxation time as the formation time could overestimate the fraction of galactic halos or axion miniclusters that host a soliton.
}

\begin{document}
\maketitle
\flushbottom

\section{Introduction}
\label{sec:intro}

Ultralight bosons can cluster like cold dark matter (DM) on cosmological scales. Within a halo, however, many bosons can occupy a single de Broglie volume, and their collective motion is well described by a classical wave~\cite{Hu:2000ke, Hui:2016ltb, Hui:2021tkt}. An axion field displaced from its potential minimum in the early Universe can supply cold DM once it begins to oscillate~\cite{Preskill:1982cy, Abbott:1982af, Dine:1982ah}. The same oscillations can resonantly produce dark photon DM~\cite{Agrawal:2018vin, Co:2018lka, Kitajima:2023pby}, a process that can be more efficient for a flattened axion potential~\cite{Zhang:2025pgb}. For production after inflation with a finite correlation length, limits on excess primordial density fluctuations and on the smoothing of structure by free streaming together imply $m\gtrsim10^{-19}\,\eV$~\cite{Amin:2022nlh}. Within a halo of scalar wave DM, interference produces density fluctuations whose gravity heats stellar orbits. The small sizes and low stellar velocity dispersions of the ultrafaint dwarf galaxies Segue~1 and Segue~2 limit this heating and imply $m>3\times10^{-19}\,\eV$~\cite{Dalal:2022rmp, May:2025ppj}.

Near the center of a halo, self-gravity can bind the waves into a dense, coherent core called a soliton~\cite{Schive:2014dra, Veltmaat:2018dfz, Hui:2020hbq}. Cosmological simulations find that more massive halos generally host more massive cores, with much of the scatter in relaxed halos tied to the motion of the surrounding waves~\cite{Schive:2014hza, Liao:2024zkj}. For galaxies that follow this relation, the gravity of the core should produce an inner peak in the rotation curve comparable in height to the peak in the outer halo~\cite{Bar:2018acw}. A sufficiently compact soliton can also reveal itself by briefly (de)magnifying a background star as it crosses the line of sight \cite{Zhang:2025kze}. Searches for such microlensing events constrain how much DM can reside in solitons of a given mass and radius~\cite{Croon:2020wpr, Fujikura:2021omw}. If dark photons couple to ordinary photons, two dark photon solitons could merge into a core massive enough to amplify electromagnetic waves resonantly and emit a narrowband radio burst~\cite{Amin:2023imi, Amaral:2025fcd}. The expected rates of lensing and merger events depend on how much DM has already collected in solitons. To predict that abundance, we need to understand how waves in an initially diffuse halo assemble into a bound core and how long this takes.

Axion miniclusters illustrate why the time to first binding matters. These bound clumps grow out of primordial axion density fluctuations~\cite{Kolb:1993zz}. Once an axion star forms inside a minicluster, it can accrete the surrounding waves~\cite{Eggemeier:2019jsu, Dmitriev:2023ipv}, but a late start leaves less time for growth before the host merges or is disrupted~\cite{Chang:2024fol, Dmitriev:2026qed}. A soliton can form during collapse if escaping scalar waves carry away enough energy~\cite{Seidel:1993zk, Guzman:2006yc}. Even if the halo settles without a core, weak gravitational encounters continue to redistribute momentum among its waves. As low-momentum states fill, Bose enhancement favors further scattering into them~\cite{Semikoz:1995rd, Bar-Or:2020tys, Levkov:2018kau}. In simulations with Newtonian gravity alone, enough slow waves collect coherently to bind on the gravitational relaxation timescale, the time over which repeated encounters substantially change a typical wave's momentum~\cite{Levkov:2018kau, Chen:2020cef}.

When DM has self-interactions, a soliton need not form on the halo relaxation timescale. A repulsive local interaction can scatter waves efficiently in the diffuse halo~\cite{Chen:2021oot, Kirkpatrick:2021wwz} while making it harder for gravity to bind them in a dense seed~\cite{Chavanis:2011zi}. In simulations with strong local repulsion, the peak density begins the sustained rise associated with condensation well after the estimated relaxation time~\cite{Jain:2023tsr}. The energy cost of assembling a seed may also depend on how sharply its density varies. Such density-gradient interactions arise from finite-range scattering in dilute atomic gases~\cite{2003PhRvA..67e3612F, 2007PhRvA..75a3615C}. For scalar DM, a nonminimal coupling to spacetime curvature generates both a local and a density-gradient interaction~\cite{Zhang:2024bjo, Chen:2024pyr}. How do these interactions change the momentum relaxation time, and when does it provide a reliable estimate of the time needed to form the first soliton?

In Sec.~\ref{sec:field}, we calculate the momentum relaxation time for independent local and density-gradient self-interactions. For a seed on the de Broglie scale, the ratio of repulsive interaction energy to gravitational binding energy gives a simple criterion for when condensation can take much longer than relaxation. In Sec.~\ref{sec:nonminimal}, we use simulations with nonminimal coupling to gravity to test whether soliton formation tracks the predicted relaxation time. We discuss the implications for halos and axion miniclusters in Sec.~\ref{sec:discussion}. We use natural units with $\hbar=c=1$.

\section{Kinetic relaxation and soliton condensation}
\label{sec:field}

\subsection{Field equations and kinetic relaxation in Newtonian gravity}

In the nonrelativistic limit, the Schroedinger-Poisson equations describe scalar DM waves moving under their own gravity~\cite{Namjoo:2017nia, Salehian:2021khb, Zhang:2023ktk}. Averaging over the rapid oscillations at the boson mass $m$ leaves a slowly varying amplitude $\psi(\bx,t)$, with number density $n=|\psi|^2$ and mass density $\rho=mn$. To study how self-interactions affect core formation, we include a local and a density-gradient term in the wave equation,
\begin{align}
\label{field}
i\pd_t\psi =-\frac{\nabla^2}{2m}\psi+m\Phi_\mrm{N}\psi
+\frac{g_1}{\MP^2} |\psi|^2\psi +\frac{g_2}{m^2\MP^2} (\nabla^2|\psi|^2)\psi \sep
\nabla^2\Phi_\mrm{N} = 4\pi G\rho ~,
\end{align}
where $\Phi_\mrm{N}$ is the Newtonian potential, $\MP=(8\pi G)^{-1/2}$ is the reduced Planck mass, and $g_1$ and $g_2$ are independent real dimensionless couplings. A positive $g_1$ resists compression, while a negative $g_2$ raises the energy cost of steep density gradients. A quartic scalar self-interaction contributes to $g_1$, and a nonminimal coupling to gravity can generate both terms; see App.~\ref{app:interactions} for a brief review.

In a diffuse halo, weak gravitational encounters populate slow modes. Once enough of these waves collect coherently, their own gravity can bind them. Simulations of a homogeneous bath with only Newtonian gravity find that the first soliton forms on the gravitational relaxation timescale. For mean number density $\bar n$ and characteristic speed $v_0$, its leading-logarithmic estimate is~\cite{Levkov:2018kau}
\begin{align}
\label{tau_gr}
\tau_{\mrm{gr}}=\frac{16\sqrt2\,b}{3\pi}
\frac{\MP^4 m v_0^6}{\bar n^2\,\Lambda}\sep \Lambda=\ln(mv_0R) ~.
\end{align}
The Coulomb logarithm $\Lambda$ accounts for weak deflections over distances from the characteristic wavelength $(mv_0)^{-1}$ to the outer scale $R$. The kinetic regime requires $mv_0R\gg1$ and $mv_0^2\tau_\mrm{gr}\gg1$. The normalization $b\sim 1$ depends on the initial velocity distribution and the criterion for condensation. 

\subsection{Momentum redistribution and viscosity cross section}
\label{sec:kernel}

Over what time do repeated collisions change a typical momentum by an amount of order $mv_0$? In a homogeneous bath with random wave directions, successive weak deflections add in mean square. Let $D_p$ be the mean-square momentum change per unit time before Bose enhancement. In a highly occupied bath, bosons scatter preferentially into already populated modes. The leading stimulation terms cancel between a collision and its reverse, leaving one extra factor of the occupation number in the net rate (see App.~\ref{app:transport}). We approximate this factor by the typical occupation $f_{\mrm{typ}}\sim\bar n/(mv_0)^3$. Setting $\la|\Delta\bp|^2\ra\sim f_{\mrm{typ}}D_p t$ equal to $(mv_0)^2$ gives the redistribution time
\begin{align}
\label{redistribution_time}
\tau_\mrm{relax} \sim \frac{(mv_0)^2}{f_{\mrm{typ}}D_p}
\sim \frac{(mv_0)^2}{f_{\mrm{typ}}\bar n m^2\la u^3\sigma_\eta\ra} ~.
\end{align}
Here $u$ is the relative speed of an incoming pair and $\sigma_\eta$ is the cross section weighted by momentum deflection. At fixed $u$, the incident flux supplies a factor $\bar n u$, while either wave's squared momentum in the center-of-mass frame contributes $p^2=(mu/2)^2$. Their product gives the $u^3$ weight in the average over incoming pairs.

Which deflections redistribute momentum? For two identical bosons, forward scattering leaves both momenta unchanged, and backward scattering simply exchanges them. A collision through angle $\chi$ gives either wave a transverse momentum of magnitude $p\sin\chi$. Its square, in units of $p^2$, gives the weight $\sin^2\chi$ in the viscosity cross section~\cite{Colquhoun:2020adl, Girmohanta:2022dog},
\begin{align}
\label{viscosity_cross_section}
\sigma_\eta = \frac12\int d\Omega\,\sin^2\chi\,|f(\chi)|^2 ~.
\end{align}
Here $f(\chi)$ is the scattering amplitude. The integral sums over outgoing directions at fixed incoming momentum $p$. The factor $1/2$ counts each identical final pair once over the full solid angle.

To find $f(\chi)$ for the interactions in Eq.~\eqref{field}, we use the first Born approximation. For weak scattering, we replace the relative wave function in the interaction term with the incident plane wave. This gives the amplitude $-m_{\mrm{red}}T(Q)/(2\pi)$ for one assignment of the outgoing momenta~\cite{Sakurai:2011zz}. Here $m_{\mrm{red}}=m/2$ is the reduced mass and $T(Q)$ is the Fourier transform of the two-body potential,
\begin{align}
\label{scattering_kernel}
T(Q)=-\frac{m^2}{2\MP^2Q^2}+\frac{g_1}{\MP^2} - \frac{g_2Q^2}{m^2\MP^2} ~,
\end{align}
where $Q>0$ is the magnitude of the momentum transfer. The three terms come from Newtonian gravity, the local interaction and the density Laplacian, for which $\nabla^2\to-Q^2$. In an elastic collision the incoming momenta $\bp,-\bp$ become $\bp',-\bp'$, with $|\bp'|=|\bp|=p$. Either outgoing momentum can belong to the boson that entered with $\bp$. The corresponding transfers are $Q_t=2p\sin(\chi/2)$ and $Q_u=2p\cos(\chi/2)$, and Bose symmetry makes their amplitudes add,
\begin{align}
\label{born_amplitude}
f(\chi) = -\frac{m}{4\pi}\big[T(Q_t)+T(Q_u)\big]
=\frac{Gm^3}{p^2}\l[\frac1{\sin^2\chi}-4a\r] \sep
a = g_1\frac{p^2}{m^2}-2g_2\frac{p^4}{m^4} ~.
\end{align}
Since $Q_t^2+Q_u^2=4p^2$, the gradient contribution is independent of angle at fixed $p$ but grows as $p^2$. The local contribution is independent of $p$. Both interfere with the gravitational amplitude.

To evaluate the redistribution time, we integrate $|f(\chi)|^2$ over outgoing angles in Eq.~\eqref{viscosity_cross_section}, excluding momentum transfers below $Q_{\min}=2\pi/R$ in either assignment for an outer encounter scale $R$. We then average $u^3\sigma_\eta$ over incoming pairs, which depends on the halo's velocity distribution. An isotropic Maxwellian, $P_1(\b{v})\propto\exp(-v^2/v_0^2)$ with one-dimensional dispersion $\sigma_v=v_0/\sqrt2$, is a useful approximation for a relaxed halo region with a broad, nearly Gaussian velocity distribution. Another useful distribution we consider is an isotropic shell, for which every wave has speed $v_0$ and the relative speed depends on the angle between the incoming velocities. For $Q_{\min}\ll mv_0$, these averages give (see App.~\ref{app:transport} for more details)
\begin{align}
\label{tau_relax}
\tau_\mrm{relax} &\simeq \frac{C_D}{4\pi^2}\,\frac{m^3v_0^6}{G^2\bar\rho^2\,[\Lambda_D+\mcal K_D(x_1,x_2)]} ~,\\
\label{K_Maxwell}
\mcal K_\mrm{Maxwell} &= -4x_1+8x_2+\frac{16}{3}x_1^2-32x_1x_2+64x_2^2 ~,\\
\label{K_shell}
\mcal K_\mrm{shell} &= -\frac83x_1+\frac{16}{5}x_2+\frac{32}{15}x_1^2-\frac{128}{21}x_1x_2+\frac{128}{27}x_2^2 ~.
\end{align}
Here, we set $C_D=\sqrt{2}\,b/(3\pi)$ to match the leading-logarithmic normalization of Eq.~\eqref{tau_gr}, the mean mass density is $\bar\rho=m\bar n$, and the couplings enter through $x_1=g_1v_0^2$ and $x_2=g_2v_0^4$. The subscript $D$ distinguishes the Maxwellian from the equal-speed shell. The coefficients in $\mcal K_D$ differ because the two distributions give different weights to pairs at a given relative speed. At first order in the couplings, interference with gravity slows relaxation for positive $g_1$ and speeds it up for positive $g_2$ in both baths. The relative speeds also enter the Coulomb logarithm. With $A=2mv_0/Q_{\min}$, the Maxwellian average gives $\Lambda_\mrm{Maxwell}=\ln(A/\sqrt2)-\gamma_\mrm{E}/2$, where $\gamma_\mrm{E}$ is Euler's constant. For the shell, we set the leading logarithm to zero for pairs with $mu<Q_{\min}$ before averaging, which gives $\Lambda_\mrm{shell}=\ln A-1+1/A$.

\subsection{From momentum redistribution to soliton condensation}
\label{sec:binding}

Scattering populates low-momentum states, but the slow waves can still be spread throughout the halo. The first soliton appears when enough slow waves gather coherently into a localized, self-bound core. Consider a seed on the de Broglie scale $\ell_\mrm{dB}=(m\sigma_v)^{-1}$, where $\sigma_v$ is the one-dimensional velocity dispersion. Once it binds, the seed can adjust on its crossing time $\ell_\mrm{dB}/\sigma_v$. This is much shorter than $\tau_\mrm{relax}$ in the kinetic regime $mv_0^2\tau_\mrm{relax}\gg1$. If the seed accumulates the mass it needs to bind in about one relaxation time, we expect the soliton condensation time to satisfy $\tau_\mrm{cond} \sim \tau_\mrm{relax}$.

Self-interactions change how much mass must gather before a seed can bind. For $N$ particles at fixed width and shape, the gravitational and interaction energies both scale as $N^2$, while the kinetic energy scales as $N$. Adding mass can overcome wave pressure only if the $N^2$ terms lower the energy overall. To estimate the particle number needed for binding, we take a seed of width $\ell$ with Gaussian number density $n=N e^{-r^2/\ell^2}/(\pi^{3/2}\ell^3)$ and negligible internal flow. Evaluating the seed energy in App.~\ref{app:stability} gives $E<0$ for $N>N_\mrm{B}(\ell)$, with
\begin{align}
\label{binding_threshold}
N_\mrm{B}(\ell)=\frac{3\sqrt{2\pi}}{4Gm^3\ell F(\ell)} \sep
F(\ell)=1-\frac{2g_1}{(m\ell)^2}+\frac{6g_2}{(m\ell)^4}>0 .
\end{align}
At $\ell_\mrm{dB}$, the ratio of the interaction energy to the magnitude $|W|$ of the gravitational energy is $\eta_\mrm{dB} = 2g_1 \sigma_v^2-6g_2 \sigma_v^4$ and $F(\ell_\mrm{dB}) = 1-\eta_\mrm{dB}$. For strong repulsion with $\eta_\mrm{dB}\ge1$, no amount of mass can bind a Gaussian seed at this width. With only one interaction present, this occurs at $g_1\sigma_v^2\ge1/2$ or $g_2\sigma_v^4\le-1/6$. Nevertheless, a wider seed may still bind because the local and gradient interaction energies decrease relative to gravity as $\ell^{-2}$ and $\ell^{-4}$, respectively.

If a de Broglie-sized seed cannot bind, how long does it take the slow waves to assemble a wider bound core? From Eq.~\eqref{binding_threshold}, gravity cancels repulsion at $\ell_\mrm{min}=\sqrt{2g_1}/m$ for a local interaction ($g_1>0$, $g_2=0$) and at $\ell_\mrm{min}=(6|g_2|)^{1/4}/m$ for a density-gradient interaction ($g_1=0$, $g_2<0$). At this width the kinetic energy keeps the seed unbound, and a seed can bind only if $\ell>\ell_\mrm{min}$ and $N> N_\mrm{B}(\ell)$. Before self-gravity becomes important, Eq.~\eqref{field} gives a characteristic evolution time proportional to $\ell^2$ for dynamically similar fluctuations.\footnote{With gravity neglected, Eq.~\eqref{field} admits a scaling symmetry for either interaction alone. For any $s>0$, a solution $\psi(t,\bx)$ yields another solution $s^{-1}\psi(s^{-2}t,s^{-1}\bx)$ for the local interaction or $\psi(s^{-2}t,s^{-1}\bx)$ for the density-gradient interaction.} Suppose scattering assembles a seed on the de Broglie scale in about one relaxation time and its width grows appreciably on that timescale. If it follows this scaling as it gathers mass and binds at a width of order $\ell_\mrm{min}$, we estimate
\begin{align}
\frac{\tau_\mrm{cond}}{\tau_\mrm{relax}} \sim \l( \frac{\ell_\mrm{min}}{\ell_\mrm{dB}} \r)^2 ~.
\end{align}
For $\ell_\mrm{min}\gg\ell_\mrm{dB}$, this estimate scales as $g_1\sigma_v^2$ for local repulsion and as $\sqrt{|g_2|}\,\sigma_v^2$ for repulsion from density gradients.

\subsection{Comparison with previous work}
\label{sec:kinetic_comparison}

An attractive local interaction ($g_1<0$, $g_2=0$) lowers the mass needed for binding, so condensation can still occur on the relaxation timescale. An early estimate gave $\tau_\mrm{relax}\propto |g_1|^{-1}$ when the interaction dominates~\cite{Kirkpatrick:2020fwd}. Accounting for the loss of phase coherence between waves of different momenta gives a rate proportional to the square of the contact amplitude~\cite{Kirkpatrick:2021wwz}, yielding $\tau_\mrm{relax}\propto |g_1|^{-2}$ as in Eq.~\eqref{tau_relax}. Simulations found the same scaling for the condensation time in this regime~\cite{Chen:2021oot}. 

For a repulsive local interaction ($g_1>0$, $g_2=0$), interference between the local and gravitational amplitudes slows momentum redistribution. In a Maxwellian bath, we find that the relaxation rate reaches its minimum at $g_1\sigma_v^2=3/16$. A rate model fitted to the onset of peak-density growth places the minimum at $g_1\sigma_v^2 \simeq 1/4$~\cite{Jain:2023tsr}. As repulsion grows stronger, contact scattering becomes rapid again, but the slow waves it supplies are harder to bind. At $g_1\sigma_v^2\ge1/2$, a Gaussian seed can bind only at a width larger than $\ell_\mrm{dB}$. Ref.~\cite{Jain:2023tsr} estimated this delay by assuming that the number of relaxation times needed for condensation scales with the ratio of the fluctuation densities at relaxation and at nucleation. Under strong repulsion this density ratio grows as $g_1\sigma_v^2$, giving the same coupling dependence for $\tau_\mrm{cond}/\tau_\mrm{relax}$ as the self-similar growth estimate in Sec.~\ref{sec:binding}.

A nonminimal coupling to gravity generates both local and density-gradient interactions. Earlier work showed that this coupling can limit the central amplitude of a soliton~\cite{Zhang:2024bjo} and that a growing core can collapse upon reaching a critical density~\cite{Chen:2024pyr}. These studies leave open how the density-gradient interaction affects the rate of momentum redistribution in the halo and whether a soliton forms on the same timescale.

\section{Numerical tests of soliton condensation}
\label{sec:nonminimal}

To see whether condensation begins on the predicted relaxation timescale, we track the peak density in simulations of a scalar field coupled nonminimally to gravity and record the onset of its sustained rise. In the absence of a bare quartic self-interaction, the nonminimal coupling $\xi$ gives $g_1=\xi$ and $g_2=\xi^2/2$ (see App.~\ref{app:interactions} for a brief review). Comparing runs at $\xi$ and $-\xi$ lets us study local attraction and repulsion at the same density-gradient coupling.

\subsection{Simulation setup}
\label{sec:setup}

We prepare a statistically homogeneous wave bath by populating an isotropic shell of Fourier modes centered on $p=mv_0$~\cite{Levkov:2018kau}. This leaves the slower modes initially empty, so their subsequent occupation traces momentum redistribution. With $p=|\bp|$, the initial Fourier amplitudes are
\begin{align}
\frac{dN}{dp}=N\,\delta(p-mv_0) \sep
\psi_{\bp}(0)=\sqrt{N_{\bp}}\,e^{i\theta_{\bp}} ~.
\end{align}
Here $N_{\bp}$ is the occupation of the mode $\bp=2\pi\b{j}/L$, with $\b{j}$ an integer vector, and $N=\sum_{\bp}N_{\bp}$ is the total particle number. The phase $\theta_{\bp}$ is assigned randomly to the occupied modes. An inverse Fourier transform gives the initial field $\psi(0,\bx)=L^{-3/2}\sum_{\bp}\psi_{\bp}(0)e^{i\bp\cdot\bx}$. We then evolve the field with a pseudospectral Schroedinger-Poisson solver on a $128^3$ grid~\cite{Du:2018qor, Mocz:2017wlg}.

We measure length, time, mass, and number density in units of $L_0=1/(mv_0)$, $t_0=1/(mv_0^2)$, $M_0=v_0/(Gm)$ and $n_0=2m\MP^2v_0^4$, respectively. Within the nonrelativistic regime, the scaling symmetry of Eq.~\eqref{field} gives the same dimensionless evolution for different $m$ and $v_0$ at fixed $L/L_0$, $M_\mrm{box}/M_0$, $\xi v_0^2$ and initial field in these units.

To isolate core formation from collapse on the scale of the box, we choose $L$ and $M_\mrm{box}$ so that the fundamental mode $k_{\min}=2\pi/L$ is Jeans stable. For the initial shell in Newtonian gravity, the long-wavelength stability criterion is $k_\mrm{J,kin}^2/k_{\min}^2=GM_\mrm{box}/(\pi L v_0^2)<1$~\cite{Levkov:2018kau}. We use six pairs $(L/L_0,M_\mrm{box}/M_0)$, namely $(30,20)$, $(30,30)$, $(40,30)$, $(40,40)$, $(50,50)$ and $(50,60)$. All six satisfy the criterion, with the largest ratio, $1.2/\pi\simeq0.38$, attained for $(50,60)$. For each pair, we vary $\xi v_0^2$ from $-0.5$ to $0.5$ in steps of $0.1$, giving 66 simulations in total.

\subsection{Evolution of dark matter halos}
\label{sec:formation}

\begin{figure}
\centering
\includegraphics[width=\linewidth]{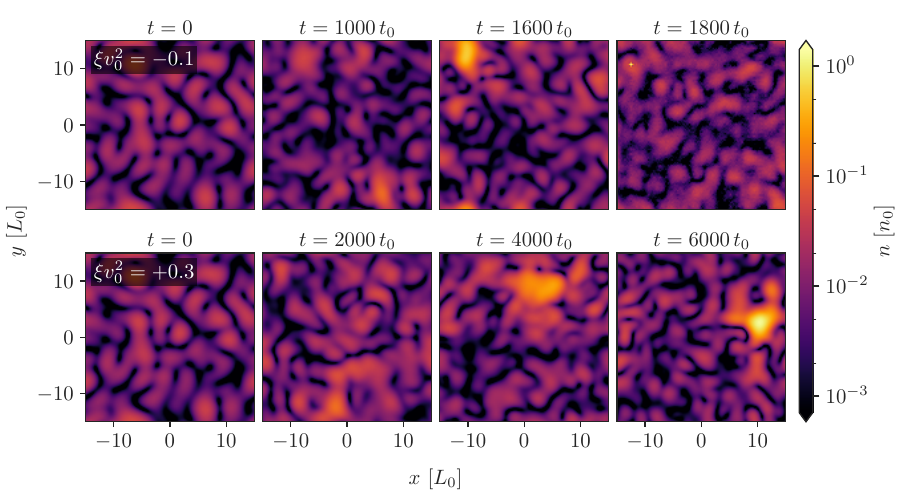}
\caption{Evolution of number-density slices. A compact core emerges from the interference pattern by $t=1600t_0$ for $\xi v_0^2=-0.1$ (top) and by $t=4000t_0$ for $\xi v_0^2=+0.3$ (bottom). By $t=1800t_0$, the core in the top row has collapsed to a scale the grid cannot resolve.}
\label{fig:density}
\end{figure}

Initially, interference between the waves produces peaks in the number density. To see how a compact core emerges from these fluctuations, Fig.~\ref{fig:density} follows two runs with the same initial field, box size $L=30L_0$ and mass $M_\mrm{box}=20M_0$. With $\xi v_0^2=-0.1$, a core is visible by $t=1600t_0$ and its peak density reaches $119n_0$ by $t=1800t_0$, when the core has collapsed. With $\xi v_0^2=+0.3$, the bath is still diffuse at $t=2000t_0$, and a compact core becomes visible by $t=4000t_0$.

\begin{figure}
\centering
\includegraphics[width=0.49\linewidth]{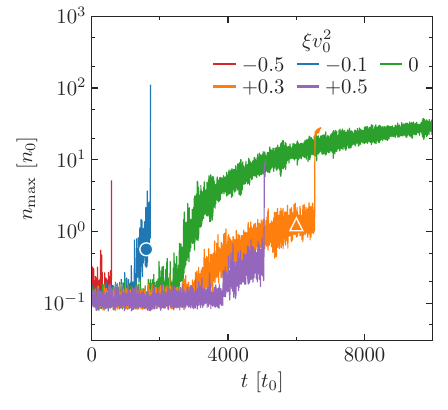}\hfill
\includegraphics[width=0.49\linewidth]{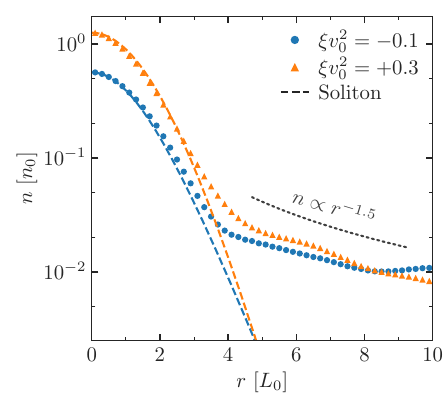}
\caption{Peak number density as a function of time (left) and radial number-density profiles (right). For nonzero $\xi$, the core collapses once its central number density reaches a coupling-dependent critical value and eventually becomes too small for the simulation grid to resolve. The circle ($\xi v_0^2=-0.1$, $t=1600t_0$) and triangle ($\xi v_0^2=+0.3$, $t=6000t_0$) mark the snapshots shown on the right. Dashed curves show stationary soliton profiles matched to the central density of each core.}
\label{fig:profiles}
\end{figure}

We track the growth of density fluctuations through the peak number density $n_{\max}(t)$ in the left panel of Fig.~\ref{fig:profiles}. Its sustained rise begins earlier for negative $\xi$ than for $\xi=0$, and later for positive $\xi$. In particular, the runs at $\xi v_0^2=\pm0.5$ show the effect of changing local attraction to repulsion at fixed density-gradient coupling. For nonzero $\xi$, we truncate the curves in Fig.~\ref{fig:profiles} when $n_{\max}$ first exceeds ten times the maximum central number density of a stationary soliton at that coupling~\cite{Chen:2024pyr}. Beyond this point, the grid can no longer resolve the collapsed core.

To test whether the growing peaks have the structure of solitons, we average the number density in spherical shells around each peak and compare it with a stationary soliton solution at the same $\xi$~\cite{Zhang:2024bjo}. The result is shown in the right panel of Fig.~\ref{fig:profiles}. After matching the central density, we find that the inner profile follows the soliton solution for both cores in Fig.~\ref{fig:density}. Farther out, the profiles fall roughly as $n\propto r^{-1.5}$ toward the surrounding bath density.

\subsection{Soliton condensation time}
\label{sec:fit}

\begin{figure}
\centering
\includegraphics[width=0.5\linewidth]{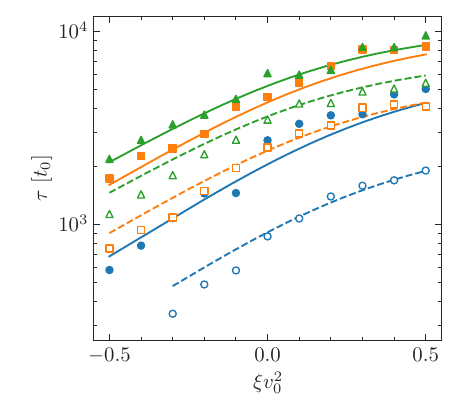}%
\includegraphics[width=0.5\linewidth]{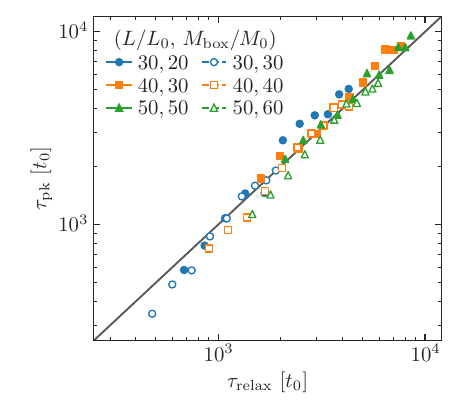}
\caption{The left panel shows how the measured peak-density onset times $\tau_\mrm{pk}$ (points) and predicted relaxation times $\tau_\mrm{relax}$ (curves) vary with $\xi v_0^2$. The right panel compares the two times for all 64 runs, with the diagonal marking equality.}
\label{fig:timing}
\end{figure}

We compare the soliton condensation time inferred from the simulations with the relaxation time predicted for the initial wave bath. The left panel of Fig.~\ref{fig:timing} shows how the measured onset of sustained peak-density growth, $\tau_\mrm{pk}$, varies with $\xi v_0^2$ at fixed box size and mass. The curves give the predicted relaxation time, $\tau_\mrm{relax}$, with one normalization for all six pairs. The right panel compares the two times directly. The runs at all three box sizes cluster around the line of equality, with 16th and 84th percentiles of $0.87$ and $1.13$ for $\tau_\mrm{pk}/\tau_\mrm{relax}$.

Interference in the initial bath produces short-lived density peaks, so we look for a rise that outlasts these fluctuations. We use the full time series of $n_{\max}(t)$ and take its median over $50t_0\le t\le300t_0$ as the baseline. We define $\tau_\mrm{pk}$ as the first time $n_{\max}$ exceeds three times this baseline and remains above the threshold at every recorded output over the next $30t_0$. For example, the $\xi v_0^2=+0.3$ run in Fig.~\ref{fig:profiles} gives $\tau_\mrm{pk} \simeq 3730t_0$. Two of the 66 runs ($L=30L_0$, $M_\mrm{box}=30M_0$, $\xi v_0^2=-0.5$ and $-0.4$) collapse before $60t_0$, too early to establish a baseline. Fig.~\ref{fig:timing} includes all 64 remaining runs.

For the analytic prediction, we adopt the shell relaxation time, Eqs.~\eqref{tau_relax} and \eqref{K_shell}, using the mean density $\bar\rho=M_\mrm{box}/L^3$ and the smallest nonzero box wavenumber $Q_{\min}=2\pi/L$. With $x=\xi v_0^2$, this gives
\begin{align}
\label{tau_xi}
\tau_\mrm{relax}\simeq\frac{C_\mrm{shell}}{4\pi^2}
\frac{m^3v_0^6}{G^2\bar\rho^2\,[\Lambda_\mrm{shell}+\mcal K_\mrm{shell}(x,x^2/2)]} \sep
\Lambda_\mrm{shell}=\ln\!\l(\frac{mv_0L}{\pi}\r)-1+\frac{\pi}{mv_0L} ~.
\end{align}
In these runs, we do not expect repulsion to delay condensation substantially beyond $\tau_\mrm{relax}$. The initial shell has $\sigma_v^2=v_0^2/3$, so for a Gaussian seed of de Broglie width, the ratio of interaction energy to the magnitude of the gravitational energy is $\eta_\mrm{dB}=(2x-x^2)/3\le1/3$. This is below the strong-repulsion threshold $\eta_\mrm{dB}=1$ in Sec.~\ref{sec:binding}, so a seed can bind at this width once it has gathered enough mass. Fitting the normalization to all 64 onset times gives $C_\mrm{shell}=6.05\times10^{-2}$ ($b=0.403$), with a root-mean-square value of $0.13$ for $\ln(\tau_\mrm{pk}/\tau_\mrm{relax})$.

\section{Summary and outlook}
\label{sec:discussion}

Local and density-gradient self-interactions affect how quickly waves exchange momentum in a DM halo and how much mass a coherent seed needs to bind. We derived the momentum relaxation time for these couplings and identified when repulsion can delay condensation. If repulsion balances or exceeds gravity in a Gaussian seed of de Broglie width, adding mass can no longer bind the seed at that width. Slow waves may still bind over a wider region, but assembling such a coherent seed can take longer than one relaxation time. We tested the relaxation estimate in simulations of a scalar field nonminimally coupled to gravity, comparing local attraction and repulsion at the same density-gradient coupling. After fitting a single normalization across 64 runs, we found that the central $68\%$ of onset times for sustained peak-density growth fell between $0.87$ and $1.13$ relaxation times.

In the Newtonian limit, our relaxation time recovers the kinetic estimate for gravitational condensation~\cite{Levkov:2018kau}. For strong local repulsion, our estimate based on self-similar seed growth gives the same linear increase in $\tau_\mrm{cond}/\tau_\mrm{relax}$ with $g_1$ at fixed velocity dispersion as an earlier density-based estimate for peak onset~\cite{Jain:2023tsr}.

If soliton formation is substantially delayed, estimates based on the core-halo mass relation~\cite{Kawai:2023okm} could overstate the core's contribution to the inner rotation curve~\cite{Bar:2018acw}. In axion miniclusters, self-interactions may cause axion stars to form earlier or later than expected from Newtonian gravity alone, which could shift the predicted axion-star mass distribution~\cite{Chang:2024fol}. More broadly, the abundance and distribution of solitons enter predictions for microlensing event rates~\cite{Croon:2020wpr, Fujikura:2021omw} (including possible dimming events from nonminimally coupled cores~\cite{Zhang:2025kze}), stellar heating in ultrafaint dwarf galaxies~\cite{Chang:2024fol}, and radio bursts from soliton mergers~\cite{Amin:2023imi, Amaral:2025fcd}. Our results provide a quantitative estimate of the soliton formation time and a simple criterion for when repulsion can delay condensation beyond the momentum relaxation time.

\acknowledgments

We thank Jun-Yao Zhou for collaborating with us during the early stages of this project and Zhipan Li for assistance in setting up the computing clusters. The School of Physical Science and Technology at Southwest University partly provided computational resources for this work. JC acknowledges support from the Fundamental Research Funds for the Central Universities (Grant No.~SWU-KR22012) and the Chongqing Natural Science Foundation (Grant No.~CSTB2023NSCQ-MSX0453). HYZ acknowledges support from the Shanghai Magnolia Plan Pujiang Program (Grant No.~25PJA073).

\appendix

\section{Self-interactions and nonminimal gravitational interactions}
\label{app:interactions}

As one realization of the interactions in Eq.~\eqref{field}, we consider a real scalar field $\f$ with a quartic self-interaction and a nonminimal coupling to gravity~\cite{Zhang:2024bjo}. Its relativistic action is
\begin{align}
\label{scalar_action}
S = \int d^4x\,\sqrt{-g}\l[
\frac{\MP^2}{2}R-\frac12\pd_\mu\f\,\pd^\mu\f
-\frac{m^2}{2}\f^2-\frac{\lambda}{4!}\f^4-\frac{\xi}{2}R\f^2\r] ~,
\end{align}
where $R$ is the Ricci scalar. In the nonrelativistic approximation, we use the weak-field metric $ds^2 = -(1+2\Phi)dt^2+(1-2\Phi)d\bx^2$ and write
\begin{align}
\label{scalar_envelope}
\f(\bx,t) = \frac{1}{\sqrt{2m}} \l[ e^{-imt}\psi(\bx,t) + e^{imt}\psi^*(\bx,t) \r] \sep
n=|\psi|^2 \sep
\rho=mn ~.
\end{align}
The envelope $\psi$ varies on time and length scales large compared with $m^{-1}$, and $|\Phi|\ll1$, $|\lambda|\f^2\ll m^2$ and $|\xi R|\ll m^2$. Averaging over the mass oscillation at fixed $\psi$ gives $\la\f^2\ra_m = n/m$ and $\la\f^4\ra_m = 3n^2/(2m^2)$. For slowly varying curvature $R\simeq2\nabla^2\Phi$, the action reduces, up to boundary terms, to~\cite{Zhang:2024bjo, Zhang:2023fhs}
\begin{align}
\label{slow_scalar_action}
S_{\mrm{NR}} = \int d^4x\bigg[ i \dot\psi \psi^* - \frac{|\nabla\psi|^2}{2m}
- \MP^2|\nabla\Phi|^2 -m\Phi n-\frac{\lambda}{16m^2}n^2-\frac{\xi}{m}n\nabla^2\Phi\bigg] ~.
\end{align}
Varying the action with respect to $\psi^*$ and $\Phi$ gives the Schroedinger-Poisson equations
\begin{align}
\label{scalar_sp}
i\pd_t\psi = -\frac{\nabla^2}{2m}\psi+
\l(m\Phi+\frac{\lambda}{8m^2}n+\frac{\xi}{m}\nabla^2\Phi\r)\psi \sep
\nabla^2\Phi = \frac{\rho_\xi}{2\MP^2} ~,
\end{align}
where $\rho_\xi = \rho + (\xi/m^2) \nabla^2\rho$. In a periodic box the source of the Poisson equation is $\rho_\xi-\bar\rho$. We separate the potential into $\Phi=\Phi_\mrm{N}+\Phi_\xi$, where $\Phi_\mrm{N}$ is sourced by $\rho$ in isolation or by $\rho-\bar\rho$ in a periodic box. Up to a spatial constant that can be absorbed into the phase of $\psi$, Eq.~\eqref{scalar_sp} gives $\Phi_\xi=\xi\rho/(2m^2\MP^2)$. The two local terms, $m\Phi_\xi$ and $(\xi/m)\nabla^2\Phi_\mrm{N}$, each contribute $\xi n/(2\MP^2)$ up to a spatial constant. The remaining term is $(\xi/m)\nabla^2\Phi_\xi=\xi^2\nabla^2 n/(2m^2\MP^2)$. Within this slow-potential approximation, matching coefficients to Eq.~\eqref{field} gives
\begin{align}
\label{scalar_sp_couplings}
g_1 = \frac{\lambda\MP^2}{8m^2}+\xi \sep g_2 = \frac{\xi^2}{2} ~.
\end{align}

\section{Scattering and the transport estimate}
\label{app:transport}

To see how Bose stimulation enters the redistribution rate, we denote the occupation number of mode $i$ by $f_i$. In a highly occupied bath, the Bose weight for scattering from modes $1,2$ into modes $3,4$ is $f_1f_2(1+f_3)(1+f_4)$. Subtracting the rate of the reverse process cancels the quartic term, leaving $f_1f_2(f_3+f_4)-f_3f_4(f_1+f_2)$ at leading order~\cite{Levkov:2018kau, Jain:2023tsr}. In Eq.~\eqref{redistribution_time} we approximate the additional occupation factor by $f_{\mrm{typ}}$. The result is a single transport rate. To follow the occupation of each mode, we would need to solve the full collision integral.

To calculate the deflection of a given incoming pair, we integrate over the outgoing direction at fixed relative speed $u$. Each wave then has momentum magnitude $p=mu/2$ in the center-of-mass frame. In Eq.~\eqref{born_amplitude}, $Q_t^2Q_u^2=4p^4\sin^2\chi$ gives $Q_t^{-2}+Q_u^{-2}=(p^2\sin^2\chi)^{-1}$. To regulate the forward and exchange poles, we impose $Q_t,Q_u\ge Q_{\min}$. This restricts $\mu=|\cos\chi|$ to $0\le\mu\le c$, where $c=1-2z^2$ and $z=Q_{\min}/(2p)$. The allowed solid angle vanishes for $c\le0$. For $c>0$, the azimuthal integral gives $2\pi$. Folding the two hemispheres onto $0\le\mu\le c$ cancels the factor $1/2$ for identical particles. With $\sin^2\chi=1-\mu^2$, the result is
\begin{align}
\label{viscosity_integral}
\frac{p^4\sigma_\eta}{2\pi G^2m^6} 
= \int_0^c d\mu\, (1-\mu^2) \l[\frac{1}{1-\mu^2}-4a\r]^2
= J(c,a)
\equiv \operatorname{atanh} c - 8ac + 16a^2 \l(c-\frac{c^3}{3} \r) ~.
\end{align}
The gravitational term is $\operatorname{atanh}c=\ln(2p/Q_{\min})+\tfrac12\ln(1-z^2)$. For $z\ll1$ at fixed $a$, the result takes the form $J(c,a)=\ln(2p/Q_{\min})+K(a)+O(z^2)$. The finite part $K(a)=-8a+32a^2/3$ contains the interference term and the square of the short-range amplitude.

The averaged cross section depends on the velocity distribution. To average over incoming pairs, we use the normalized distribution $P_{\mrm{rel}}(u)$ of relative speeds for two waves drawn independently from the bath. Eq.~\eqref{viscosity_integral} gives $u^3\sigma_\eta=32\pi G^2m^2J(c,a)/u$ for $p=mu/2$. We denote the pair average by $\la\cdot\ra_D$. The average over incoming relative speeds weights $J(c,a)$ by $P_{\mrm{rel}}(u)/u$. In the small-cutoff limit, $\mcal K_D$ is the average of $K(a)$ with this weight normalized to unity. For both distributions we use $s=u/(2v_0)$, so $a(s)=x_1s^2-2x_2s^4$. The cutoff gives $c(s)=1-2/(As)^2$, with $A=2mv_0/Q_{\min}$, and allows scattering only for $s>\sqrt2/A$.

\subsection{Maxwellian velocities}

For the Maxwellian of Sec.~\ref{sec:kernel}, each Cartesian component of the relative velocity has variance $v_0^2$. The relative-speed distribution is $P_{\mrm{rel}}(u)=\sqrt{2/\pi}\,u^2e^{-u^2/(2v_0^2)}/v_0^3$, so the normalized weight in $s$ is $4s e^{-2s^2}$. The pair average with the cutoff retained and the leading finite interaction correction are
\begin{align}
\label{maxwellian_pair_average}
\sqrt{\frac{\pi}{2}}\,v_0\la J(c,a)/u\ra_\mrm{Maxwell} &= \int_{\sqrt2/A}^\infty 4s e^{-2s^2}J(c(s),a(s))\,ds ~,\\
\mcal K_\mrm{Maxwell} &= \int_0^\infty 4s e^{-2s^2}K(a(s))\,ds ~.
\end{align}
The moments $\int_0^\infty 4s e^{-2s^2}s^{2j}\,ds=j!/2^j$ give the Maxwellian polynomial in Eq.~\eqref{K_Maxwell}. For the gravitational term, set $y=2s^2$ and $\delta=4/A^2$. Then $\operatorname{atanh}c=\tfrac12\ln[(2y-\delta)/\delta]$. Integration by parts gives $\tfrac12 e^{-\delta/2}E_1(\delta/2)$, where $E_1(z)=\int_z^\infty e^{-t}dt/t$. Its expansion is $\Lambda_\mrm{Maxwell}+O(\delta|\ln\delta|)$. At fixed couplings, the cutoff corrections to $\mcal K_\mrm{Maxwell}$ are $O(\delta)$. When they matter, the first line of Eq.~\eqref{maxwellian_pair_average} retains the cutoff in every term.

To compare the scattering-rate minima in Sec.~\ref{sec:kinetic_comparison}, we express the fitted contact rate of Ref.~\cite{Jain:2023tsr} in our coupling convention. We denote the coupling in that work by $\lambda_\mrm{J}$. Matching the local energy density $-\lambda_\mrm{J} n^2/(2m^2)$ to $g_1 n^2/(2\MP^2)$ gives $\lambda_\mrm{J}=-8\pi Gm^2g_1$. The Gaussian speed parameter in Eq.~(12) of that reference is our one-dimensional dispersion $\sigma_v=v_0/\sqrt2$. Its plotted coupling is $\lambda_\mrm{J}\sigma_v^2/(2\pi Gm^2)=-4g_1\sigma_v^2$. Eq.~(8) of that reference gives
\begin{align}
\label{contact_rate}
\big[\tau_\mrm{relax}^\mrm{fit}(g_1\sigma_v^2)\big]^{-1}\simeq\frac{4\pi^2G^2\bar\rho^2}{m^3\sigma_v^6}
\l[\alpha_1\ln(m\sigma_v L)-8\alpha_{12}g_1\sigma_v^2+16\alpha_2 g_1^2\sigma_v^4\r] ~.
\end{align}
Here $L$ is the side length of the box, and $\alpha_1\simeq0.8$ and $\alpha_{12}\simeq\alpha_2\simeq1.2$ are fitted to peak-density onset times.\footnote{The coefficient of the quadratic self-interaction term in Eq.~(16) of Ref.~\cite{Jain:2023tsr} appears to contain a factor-of-two typo. When both expressions are written with the same normalization, Eq.~(16) gives half the coefficient in Eq.~(8). We use Eq.~(8), which agrees with the fitting formula for $r(\lambda)$ in that reference.} The fitted rate is smallest at $g_1\sigma_v^2=\alpha_{12}/(4\alpha_2)\simeq1/4$, compared with $g_1\sigma_v^2=3/16$ for the Maxwellian in Eq.~\eqref{K_Maxwell}. The contact-dominated redistribution time varies as $(g_1\sigma_v^2)^{-2}$ at fixed bath parameters; the $(g_1\sigma_v^2)^{-1}$ scaling of the onset time discussed in Sec.~\ref{sec:kinetic_comparison} additionally assumes a delay proportional to $g_1\sigma_v^2$.

\subsection{The equal-speed shell}

For the shell used in Secs.~\ref{sec:kernel} and \ref{sec:nonminimal}, both waves have speed $v_0$ and their directions are independent and isotropic. If $\theta$ is the angle between them, $s=\sin(\theta/2)$ and $\cos\theta=1-2s^2$ is uniform on $[-1,1]$. This gives $P_{\mrm{rel}}(u)\,du=2s\,ds$ for $0<s<1$. The factor $1/u$ leaves a uniform normalized weight in $s$. The corresponding averages are
\begin{align}
\label{shell_moments}
v_0\la J(c,a)/u\ra_\mrm{shell} &= \int_{\sqrt2/A}^1 J(c(s),a(s))\,ds ~,\\
\mcal K_\mrm{shell} &= \int_0^1 K(a(s))\,ds ~.
\end{align}
For $A\le\sqrt2$, the allowed solid angle vanishes, and the first integral is understood to be zero. The moments $\int_0^1s^{2j}\,ds=1/(2j+1)$ give the shell polynomial in Eq.~\eqref{K_shell}. For the timing fit we average the positive part of the leading gravitational logarithm, which gives $\Lambda_\mrm{shell} = \int_{1/A}^1\ln(As)\,ds=\ln A-1+1/A$ for $A>1$, and zero otherwise. The fit uses this logarithm and the finite interaction correction. The lower limit $1/A$ belongs to the leading-log prescription. The exact angular cutoff in the first line of Eq.~\eqref{shell_moments} instead requires $s>\sqrt2/A$. The shell fixes each wave's speed at $v_0$, while relative speeds range from $0$ to $2v_0$. Its occupation per mode depends on the shell bandwidth, so the normalization must be calibrated separately.

\section{Binding of a localized seed}
\label{app:stability}

To determine whether binding requires the seed's own gravity, we evaluate its total nonrelativistic energy in its rest frame. We remove the halo background and neglect tides. We write $E=K+W+U_1+U_2$, with the kinetic and gravitational energies given by
\begin{align}
K = \frac{1}{2m}\int d^3x\,|\nabla\psi|^2 \sep
W = -\frac{Gm^2}{2}\int d^3x\,d^3x'\,\frac{n(\bx)n(\bx')}{|\bx-\bx'|} ~,
\end{align}
and the self-interaction energies given by
\begin{align}
U_1 = \frac{g_1}{2\MP^2}\int d^3x\,n^2 \sep
U_2 = -\frac{g_2}{2m^2\MP^2}\int d^3x\,|\nabla n|^2 ~.
\end{align}
Varying $U_1$ and $U_2$ with respect to $\psi^*$ gives the interaction terms in Eq.~\eqref{field}. The negative sign in $U_2$ follows by integration by parts.

To obtain a threshold in terms of mass and size, we use a Gaussian trial profile. We take $n=N e^{-r^2/\ell^2}/(\pi^{3/2}\ell^3)$ with a spatially constant phase. Then $\int n^2d^3x=N^2/[(2\pi)^{3/2}\ell^3]$ and $\int|\nabla n|^2d^3x=3\ell^{-2}\int n^2d^3x$. Evaluating the gravitational double integral for this Gaussian density gives $W=-Gm^2N^2/(\sqrt{2\pi}\,\ell)$. Combining these terms, we have
\begin{align}
\label{seed_energy}
E_\ell=\frac{3N}{4m\ell^2}
-\frac{Gm^2N^2}{\sqrt{2\pi}\ell}
\l[1-\frac{2g_1}{(m\ell)^2}+\frac{6g_2}{(m\ell)^4}\r] ~.
\end{align}
With Newtonian gravity alone the threshold is $N_0(\ell)=3\sqrt{2\pi}/(4Gm^3\ell)$. For $F(\ell)>0$, Eq.~\eqref{seed_energy} gives $N_\mrm{B}(\ell)=N_0(\ell)/F(\ell)$ as in Eq.~\eqref{binding_threshold}. For $F(\ell)\le0$, no particle number gives $E_\ell<0$ at that width. For the specific case we study in Sec.~\ref{sec:nonminimal}, $F(\ell)=1-2z+3z^2\ge2/3$, with $z=\xi/(m\ell)^2$, so a Gaussian of any fixed width has a finite threshold. At fixed profile, self-gravity is necessary for negative energy when $E<0\le E-W$. If $E-W<0$, the interaction terms alone overcome the kinetic energy. Even without gravity, attractive self-interactions can sustain long-lived oscillons in scalar fields~\cite{Copeland:1995fq, Zhang:2020bec} and vector fields~\cite{Zhang:2021xxa}; gravity can alter the lifetimes of scalar oscillons~\cite{Zhang:2020ntm}.

\bibliographystyle{jhep}
\bibliography{ref}

\end{document}